\documentclass[a4paper,fleqn]{cas-dc}

\usepackage[authoryear]{natbib}
\usepackage{soul}
\usepackage{color}

\def\tsc#1{\csdef{#1}{\textsc{\lowercase{#1}}\xspace}}
\tsc{WGM}
\tsc{QE}
\tsc{EP}
\tsc{PMS}
\tsc{BEC}
\tsc{DE}

\begin{document}
\let\WriteBookmarks\relax
\def\floatpagepagefraction{1}
\def\textpagefraction{.001}
\newtheorem{definition}{Definition}
\newtheorem{theorem}{Theorem}
\newproof{proof}{Proof}

\relpenalty=10000
\emergencystretch=1.5em
\binoppenalty=10000

\shorttitle{Concealed instability in an extended Ornstein–Uhlenbeck process}

\shortauthors{Fortuna and Szwabiński}

\title [mode = title]{Concealed instability in an extended Ornstein–Uhlenbeck process}          



%
\author[1]{Kamil Fortuna}[type=editor,
                        auid=000,bioid=1,
                        orcid=https://orcid.org/0000-0001-5141-3583]
\cormark[1]
\ead{kamfor6@gmail.com}

\credit{Conceptualization, Methodology, Software, Validation, Formal analysis, Investigation, Visualization, Writing – Original Draft}


\author[1]{Janusz Szwabiński}[%
   orcid=https://orcid.org/0000-0002-6992-3634,
   ]
\ead{janusz.szwabinski@pwr.edu.pl}

\credit{Conceptualization, Methodology, Validation, Formal analysis, Supervision, Writing – Review \& Editing}

\affiliation[1]{organization={Hugo Steinhaus Center, Faculty of Pure and Applied Mathematics, Wrocław University of Science and Technology},
    addressline={Wyb. Wyspiańskiego 27}, 
    city={Wrocław},
    postcode={50-370}, 
    country={Poland}}

\cortext[cor1]{Corresponding author}

\begin{abstract}
Mean-reverting diffusions, and the Ornstein–Uhlenbeck process in particular, are widely used to model interest rates and other financial quantities. In their standard formulation, the mean-reversion rate is positive, so deviations from a long-run equilibrium are damped over time. We remove this sign restriction and consider an extended Ornstein–Uhlenbeck process in which the reversion parameter may also be negative. A negative parameter changes the qualitative behaviour of the process: deviations from equilibrium are amplified rather than damped, producing an unstable regime.

We show that this instability need not be immediately visible in commonly used moment-based indicators. In particular, for suitable parameter values, an unstable process can have a smaller absolute mean displacement than a stable process over an arbitrarily long finite period. Variance behaves differently when the two processes have the same volatility: in that case, the variance of the unstable process is always larger. However, if the unstable process has sufficiently lower volatility, its variance can remain below that of the stable process for an arbitrarily long finite period. We establish these properties analytically in three theorems and illustrate them numerically.

The results show that the absence of large fluctuations over a finite observation window does not, by itself, imply dynamic stability. They also highlight a limitation of assessing instability solely through marginal moments such as mean displacement and variance. The analysis provides a simple theoretical mechanism through which an unstable process can temporarily resemble relatively secure dynamics and motivates extensions with time-varying or regime-switching reversion parameters.

\end{abstract}

\begin{highlights}
\item An extended Ornstein–Uhlenbeck process allows for negative mean-reversion rates.
\item Negative reversion yields an unstable regime with exponentially growing deviations.
\item Instability can remain hidden under moment-based criteria for long periods.
\item Suitable parameter choices can make apparent security last arbitrarily long.
\item The results show limitations of moment-based indicators of financial instability. 
\end{highlights}


\maketitle

\section{Introduction}
\label{sec:introduction}

Financial crises are often preceded by periods during which aggregate indicators appear relatively stable. The banking turmoil of March 2023, when several U.S. banks failed within a short period, provides a recent example of how rapidly financial conditions can deteriorate. Episodes of this kind motivate the study of systemic risk: the possibility that distress affecting individual institutions or markets may propagate through the financial system and threaten its stability as a whole  \citep{ilin_uncertainty_2015, imf_guidance_2009, zigrand_systems_2014}.

Two features are particularly important in the systemic-risk perspective: endogeneity and amplification. Endogeneity refers to the possibility that instability arises from the internal dynamics of the financial system rather than solely from external shocks \citep{bardoscia_debtrank_2015, levy_microscopic_1995,
solomon_minsky_2013, zigrand_systems_2014}. External events may trigger a crisis, but the mechanisms that amplify the initial disturbance are generated within the system itself. Amplification is closely related to the interdependence of financial institutions and markets, through which losses can propagate and generate cascades of failures \citep{ilin_uncertainty_2015, burkholz_framework_2018, elliott_financial_2014}. These two features distinguish systemic instability from a framework in which large movements are attributed primarily to exogenous random shocks.

The idea that periods of apparent security may precede financial instability has a long history. Minsky's Financial Instability Hypothesis argues that prolonged periods of stability can encourage risk-taking and leverage, thereby increasing the vulnerability of the financial system to a subsequent downturn \citep{minsky_financial_1977}. From this perspective, the absence of large fluctuations over a given period does not necessarily imply that the underlying system is stable. This observation has motivated a broad literature on mechanisms through which financial instability can develop and become amplified \citep{moran_mays_2019, taleb_black_2007, valenti_stabilizing_2018}.

The literature on systemic risk has identified a wide range of mechanisms through which apparently local disturbances can develop into broader financial instability. These include climate-related shocks and their effects on firms and insurers \citep{fatica_floods_2026,bonaccolto_systemic_2026}, information and rating channels \citep{gefang_great_2026}, bank funding and lending decisions \citep{bittner_contagious_2026,aftab_funding_2026}, and macroprudential and housing-market mechanisms \citep{cesnak_heterogeneous_2026,oikarinen_role_2026}. Regulation itself can also alter the distribution of risks within the financial system. For example, liquidity requirements, deposit insurance, and long-term refinancing operations may reduce some sources of fragility while creating incentives or exposures that generate others \citep{bcbs_basel_2023,us_law_pub_1933,he_deposit_2026,bittner_contagious_2026}. These studies differ substantially in their mechanisms and empirical settings, but they share an important concern: financial stability cannot always be inferred from the behaviour of a single observable indicator.

The concern that low measured risk can coexist with a build-up of fragility has also been formalised in macro-finance. In the model of \citet{brunnermeier_macroeconomic_2014}, low fundamental volatility encourages higher leverage and makes the system more vulnerable to large, endogenous swings, a mechanism known as the volatility paradox. A related strand of the literature on complex systems searches for early-warning signals of critical transitions, such as rising variance and autocorrelation as a system approaches a tipping point \citep{scheffer_early-warning_2009}. In time-series econometrics, the possibility that an apparently stable series is in fact mildly explosive is the subject of a large literature on bubble detection, which tests for an autoregressive root slightly above unity \citep{phillips_limit_2007, phillips_explosive_2011, phillips_testing_2015}. The present paper is complementary to these approaches: rather than proposing a detection method, it characterises analytically when two elementary moment-based indicators can rank an unstable continuous-time process as less risky than a stable one.

In earlier work, we developed a deterministic model of the credit market in which the dynamics of loan volumes, defaults, and interest rates are derived from assumptions about credit supply, credit demand, and the distribution of firms' balance-sheet characteristics \citep{fortuna_unified_2025}. The resulting system admits different dynamical regimes, including stable states, bubbles, and crashes, depending on its parameter values. The present paper isolates one mechanism underlying this behaviour---the sign of the reversion parameter---and studies its stochastic continuous-time counterpart.

A natural mathematical framework for studying such dynamics is provided by continuous-time diffusion models. Interest rates, credit spreads, and related financial quantities are frequently represented using mean-reverting processes because of their analytical tractability \citep{mcinerney_stochastic_2015}. The classical Ornstein--Uhlenbeck process, and in finance the closely related Vasicek model \citep{vasicek_equilibrium_1977}, combines a deterministic pull towards an equilibrium level with a stochastic component. In the standard formulation, the mean-reversion parameter is positive, so deviations from equilibrium are damped over time. This assumption is natural when stability is taken as a defining feature of the dynamics, but it rules out an endogenous amplification mechanism generated by the drift itself.

The present paper develops a stochastic continuous-time counterpart of the mechanism identified in our earlier model. More specifically, we consider an extended Ornstein--Uhlenbeck process in which the reversion parameter is allowed to take either sign. A positive parameter produces the familiar stable, mean-reverting regime, whereas a negative parameter makes the equilibrium repelling and causes deviations from it to grow exponentially in the absence of stochastic fluctuations. In this sense, the model provides a minimal extension of the classical Ornstein--Uhlenbeck framework in which stable and unstable regimes are described by the same stochastic differential equation.

The consequences of allowing the reversion parameter to change sign are the main subject of this paper. We show that an unstable process can, for suitable parameter values, exhibit smaller absolute mean displacement than a stable process over an arbitrarily long finite period. A similar phenomenon occurs for variance when the unstable process is assigned a sufficiently lower volatility. By contrast, when the volatility parameters are equal, the variance of the unstable process is always larger. Thus, the ability to detect instability depends not only on the sign of the reversion parameter but also on the observation horizon and on the other parameters of the process, and under both indicators the apparent security of an unstable process is limited to a finite observation period.

These results have a simple interpretation. A negative reversion parameter creates instability, but if its absolute value is small, the resulting amplification may become visible only over a sufficiently long observation window. Consequently, a finite period of small fluctuations cannot, by itself, be interpreted as evidence of dynamic stability. The model therefore provides a simple example in which a process with fundamentally different long-run dynamics can resemble a relatively secure process when assessed using selected moment-based indicators. Conversely, the results do not imply that risk measures fail to detect instability in general: variance identifies the unstable process as the riskier one when the volatilities are equal, and the period during which either indicator ranks the unstable process as the less risky one is always finite.

Our contribution is threefold. First, we formulate an extended Ornstein--Uhlenbeck process that admits both stable and unstable regimes within a single stochastic model. Second, we analytically characterise the conditions under which instability can remain hidden according to absolute mean displacement and variance. Third, we identify an important distinction between these two indicators: variance reveals instability immediately when volatility is held fixed, but it can temporarily rank an unstable process as less variable when its volatility is sufficiently lower. These results clarify which features of the model are responsible for the apparent concealment of instability.

The paper is organised as follows. Section~\ref{sec:model} introduces the extended Ornstein--Uhlenbeck process, discusses its stable and unstable regimes, and relates the model to the credit-market framework of \citet{fortuna_unified_2025}. Section~\ref{sec:results} derives the solution and its first two moments and presents three theorems describing the concealment of instability under absolute mean displacement and variance. The theoretical results are illustrated with numerical simulations. Section~\ref{sec:conclusion} concludes and discusses the implications and limitations of the findings, including parameter identification and possible extensions to time-varying and regime-switching models.

\section{Model}
\label{sec:model}

Short-rate models remain widely used in both the theory
and practice of financial mathematics.  Because they are tractable and conceptually simple
\citep{mcinerney_stochastic_2015}, a broad class of diffusion processes has
been built on them to describe interest rates, credit spreads and related
quantities, such as instantaneous borrowing costs and instantaneous default
rates. They are grounded in  the Va\v{s}i\v{c}ek model
\citep{vasicek_equilibrium_1977}, which applies the Ornstein--Uhlenbeck process
\citep{uhlenbeck_theory_1930, karatzas_brownian_2019} to interest-rate dynamics. Most members of the
family share one ingredient: mean reversion, a tendency to gravitate towards a
long-term equilibrium, overlaid with stochastic fluctuations.

In general, a one-factor short-rate model is defined here as the unique strong
solution of the stochastic differential equation
\begin{equation}
\label{eq:short_rates_general}
    dx_t = c_t (b_t - x_t)\, dt + \sigma (t, x_t)\, dW_t,
\end{equation}
where $c_t$ is the speed of mean reversion, $b_t$ is the long-term mean level,
$\sigma(t, x_t)$ is the volatility function, and $W_t$ is a Wiener process with
respect to the probability measure $\mathbb{P}$. The drift pulls $x_t$ towards
$b_t$ at the rate $c_t$, while the noise term $\sigma (t, x_t)\, dW_t$ lets it
fluctuate around that level under the influence of stochastic factors. The
Ornstein--Uhlenbeck process is the special case of
\eqref{eq:short_rates_general} with constant parameters,
\begin{equation}
\label{eq:ornstein_uhlenbeck_positive}
   dx_t = c (b - x_t)\, dt + \sigma \, dW_t,
\end{equation}
with $b \in \mathbb{R}$ and $\sigma \in \mathbb{R}_+$. In financial
applications $x_t$ is usually either the short-term rate $r_t$ itself or its
logarithm $\ln r_t$. The pioneering Va\v{s}i\v{c}ek model
\citep{vasicek_equilibrium_1977} is exactly the Ornstein--Uhlenbeck process
\citep{karatzas_brownian_2019} applied to the dynamics of interest rates:
\begin{equation}
\label{eq:vasicek}
    dr_t = c (b - r_t)\, dt + \sigma \, dW_t.
\end{equation}

\citet{fortuna_unified_2025} proposed a system of equations for the credit
market as a whole, covering the interest rate, the volumes of loans and of
defaults in the economy, and the demand for credit. The system unifies the two Marshall--Walras equilibrium (MWE) models of \citet{solomon_minsky_2013}, which describe the loan-accelerator and the crisis-accelerator phases separately, into a single set of equations; we therefore refer to it as the unified MWE (UMWE) model.
In this systemic risk model, endogenous interactions among the aforementioned market components can trigger a crash, creating a self-reinforcing cycle in which deteriorating credit quality and rising borrowing costs amplify each other.
A single
equation for the interest rate in discrete time is derived there. Written for
the logarithm of the rate, it reads
\begin{equation}
\label{eq:it_recurrence_logarithmic}
    \ln(i(t + 1)) = (1 - a) \ln(i_{\mathrm{fix}}) + a \ln(i(t)),
\end{equation}
where $i(t)$ is the discrete-time interest rate at the moment~$t$, $i_{\mathrm{fix}}$ is
an equilibrium rate, and $a > 0$ is a parameter. It follows that
\begin{equation}
    \ln(i(t + 1)) - \ln(i(t)) = (1 - a) \left( \ln(i_{\mathrm{fix}}) -  \ln(i(t)) \right),
\end{equation}
which is a difference equation of the form
\begin{equation}
    \Delta \ln(i(t)) = (1 - a) \left( \ln(i_{\mathrm{fix}}) -  \ln(i(t)) \right) \Delta t.
\end{equation}
Its continuous-time counterpart is the differential equation
\begin{equation}
\label{eq:mean_reversion}
    dx_t = c (b - x_t) dt,
\end{equation}
under the correspondence $x_t \sim \ln(i(t))$, $c \sim (1-a)$ and
$b \sim \ln(i_{\mathrm{fix}})$.

Setting the noise aside, then, the discrete interest-rate equation of the UMWE
model \citep{fortuna_unified_2025} has the same structure as a one-factor
short-rate model driven by an Ornstein--Uhlenbeck process for the logarithm of
the rate. The correspondence is heuristic, since it rests on treating a unit
time step as if it were infinitesimal, but it carries over the structural
feature that matters here. 
The two models differ, however, in one important respect.
The conventional
Ornstein--Uhlenbeck process takes the reversion rate $c$ to be non-negative.
Reversion towards the fixed point $b$ is then built in, and every abrupt change
must come from the random component $\sigma \, dW_t$. This is hard to
reconcile with the endogeneity paradigm of systemic risk, in which the
system's own dynamics are the primary source of instability
\citep{zigrand_systems_2014}. In the UMWE model the analogue of $c$ is free to
change sign, and it is exactly this freedom that allows unstable states to be
represented. Since $c \sim (1-a)$, negative values of $c$ correspond to $a > 1$,
that is, to a recurrence \eqref{eq:it_recurrence_logarithmic} in which
deviations of the log-rate from its equilibrium are amplified at every step
rather than damped.

We therefore drop the sign restriction and consider equation \eqref{eq:ornstein_uhlenbeck_positive} for all $c \in \mathbb{R}. $ The equation is unchanged; what changes is the class of dynamics it describes.  To treat both regimes within one framework, we adopt the following definition and refer to the resulting process as the extended Ornstein–Uhlenbeck process.

\begin{definition}
\label{def:stability}
    Let $x_t$ be an Ornstein--Uhlenbeck process
    \begin{equation}
    \label{eq:ornstein_uhlenbeck}
       dx_t = c (b - x_t)\, dt + \sigma \, dW_t,
    \end{equation}
    where $b \in \mathbb{R}$, $\sigma \in \mathbb{R}_+$ and $c \in \mathbb{R}$.
    The process is said to be \emph{stable} if its reversion parameter is
    positive ($c > 0$), and \emph{unstable} if the parameter is negative
    ($c < 0$).
\end{definition}

The existence of a unique strong solution of \eqref{eq:ornstein_uhlenbeck}
follows from the Lipschitz condition \citep{oksendal_stochastic_2005}; for time-homogeneous coefficients the linear growth condition required there is implied by it. For a
stochastic differential equation of the form
\begin{equation}
   dx_t = h(x_t)\, dt + \sigma (x_t)\, dW_t
\end{equation}
a unique strong solution exists if there is a constant $L > 0$ such that, for
all $x, y \in \mathbb{R}$,
\begin{equation}
|h(x) - h(y)| + |\sigma(x) - \sigma(y)| \leq L |x - y|.
\end{equation}
For the process \eqref{eq:ornstein_uhlenbeck} we have $h(x) = c (b - x)$ and
$\sigma (x) = \sigma$, so that
\begin{equation}
\begin{aligned}
&|h(x) - h(y)| + |\sigma(x) - \sigma(y)| \\
   &= |c (b - x) - c (b - y)| + |\sigma - \sigma| \\
   &= |c|\, |x - y|.
\end{aligned}
\end{equation}
The Lipschitz condition therefore holds with $L = |c|$. The sign of $c$ plays
no role in this argument: the extended process is well defined in the stable
and the unstable regime alike. Figure~\ref{fig:ou_trajectories} shows
simulated trajectories for a range of parameters covering both regimes.

\section{Results}
\label{sec:results}

\subsection{Solution characteristics of the process}
\label{subsec:moments}

Throughout, the initial value $x_0$ is deterministic, i.e. known at time $0.$
As in the classical case $c > 0$, the solution is obtained by first rewriting
\eqref{eq:ornstein_uhlenbeck} as
\begin{equation}
	dx_t + c x_t \, dt = c b \, dt + \sigma \, dW_t.
\end{equation}
Multiplying the entire equation by $e^{ct}$ gives
\begin{equation}
e^{ct} dx_t + c e^{ct} x_t \, dt = c b e^{ct} \, dt + \sigma e^{ct} \, dW_t,
\end{equation}
that is,
\begin{equation}
d(e^{ct} x_t) = c b e^{ct} \, dt + \sigma e^{ct} \, dW_t.
\end{equation}
Integrating both sides yields
\begin{equation}
\begin{aligned}
e^{ct} x_t - x_0 &= \int_0^t c b e^{cs} \, ds + \int_0^t \sigma e^{cs} \, dW_s, \\
e^{ct} x_t - x_0 &= b(e^{ct} - 1) + \sigma \int_0^t e^{cs} \, dW_s, \\
e^{ct} x_t &= x_0 + b(e^{ct} - 1) + \sigma \int_0^t e^{cs} \, dW_s.
\end{aligned}
\end{equation}
The solution of the Ornstein--Uhlenbeck equation is therefore
\begin{equation}
\label{eq:ou_solution}
x_t = b + (x_0 - b)e^{-ct} + \sigma e^{-ct} \int_0^t e^{cs} \, dW_s.
\end{equation}
The three terms separate the influences acting on $x_t$: the level $b$, the
memory of the initial condition $x_0$, which fades when $c > 0$ and grows
exponentially when $c < 0$, and the stochastic integral that carries the random
fluctuations. The mean of $x_t$ is
\begin{equation}
\begin{aligned}
\mathbb{E}[x_t] &= \mathbb{E}\left[b + (x_0 - b)e^{-ct}
   + \sigma e^{-ct} \int_0^t e^{cs} \, dW_s\right] \\
&= b + (x_0 - b)e^{-ct}
   + \sigma e^{-ct} \mathbb{E}\left[\int_0^t e^{cs} \, dW_s\right] \\
&= b + (x_0 - b)e^{-ct} + \sigma e^{-ct} \cdot 0 \\
&= b + (x_0 - b)e^{-ct},
\end{aligned}
\end{equation}
since $\mathbb{E}\left[\int_0^t f(s)\, dW_s\right]=0$. The variance is
\begin{equation}
\begin{aligned}
\operatorname{Var}(x_t)
&= \operatorname{Var} \left( b + (x_0 - b)e^{-ct}
   + \sigma e^{-ct} \int_0^t e^{cs} \, dW_s \right) \\
&= \operatorname{Var}\left(\sigma e^{-ct} \int_0^t e^{cs} \, dW_s\right) \\
&= \sigma^2 e^{-2ct} \operatorname{Var}\left(\int_0^t e^{cs} \, dW_s\right) \\
&= \sigma^2 e^{-2ct} \int_0^t e^{2cs} \, ds \\
&= \sigma^2 e^{-2ct} \left[\frac{e^{2cs}}{2c}\right]_0^t \\
&= \sigma^2 e^{-2ct} \cdot \frac{e^{2ct} - 1}{2c} \\
&= \frac{\sigma^2}{2c} (1 - e^{-2ct}).
\end{aligned}
\end{equation}
In summary,
\begin{align}
    \mathbb{E}[x_t] &= b + (x_0 - b)e^{-ct}, \label{eq:ou_mean}\\
    \operatorname{Var}(x_t) &= \frac{\sigma^2}{2c}(1 - e^{-2ct}). \label{eq:ou_var}
\end{align}
Both expressions hold for either sign of $c$. Equivalently, substituting $u = t - s$ in the integral above yields
\begin{equation}
\label{eq:ou_var_integral}
    \operatorname{Var}(x_t) = \sigma^2 \int_0^t e^{-2cu}\, du ,
\end{equation}
a form that remains valid for $c = 0$, where it gives $\operatorname{Var}(x_t) = \sigma^2 t$. Throughout, \eqref{eq:ou_var} is understood in this sense for $c = 0$. When $c < 0$ the factor
$e^{-ct}$ grows exponentially, so the mean moves away from $b$ unless
$x_0 = b$, and the variance grows without bound. The mean displacement from the
starting point follows directly:
\begin{equation}
\label{eq:ou_displacement}
\begin{aligned}
    \mathbb{E}[x_t - x_0]
    &= b + (x_0 - b)e^{-ct} - x_0 \\
    &= b(1 - e^{-ct}) + x_0(e^{-ct}-1) \\
    &= (b-x_0)(1 - e^{-ct}).
\end{aligned}
\end{equation}

The critical case $c = 0$, which separates the stable and the unstable regime, requires a separate comment. For $c = 0$ the drift vanishes and \eqref{eq:ornstein_uhlenbeck} reduces to $dx_t = \sigma\, dW_t$, whose solution is
\begin{equation}
    x_t = x_0 + \sigma W_t,
\end{equation}
a scaled Brownian motion started at $x_0$. Its mean is $\mathbb{E}[x_t] = x_0$, so that the mean displacement vanishes for all $t$, and its variance is $\operatorname{Var}(x_t) = \sigma^2 t$, which coincides with the limit of \eqref{eq:ou_var} as $c \rightarrow 0$. In this case the level $b$ plays no role and the process has no deterministic trend at all: its evolution is purely random. The variance grows linearly in time, between the bounded variance of the stable case, which tends to $\frac{\sigma^2}{2c}$, and the exponentially growing variance of the unstable case. The case $c = 0$ thus shows that the transition between a system with an exponentially decaying deterministic trend ($c > 0$) and an exponentially growing one ($c < 0$) does not pass through an intermediate deterministic trend, but through the complete absence of it. The corresponding trajectories are shown in the grey panel of Figure~\ref{fig:ou_trajectories}.

The dispersion (coefficient of variation) $D(t)$ of the process at time $t$ is
the ratio of its standard deviation to its mean,
\[
D(t) \equiv \frac{\sqrt{\operatorname{Var}(x_t)}}{|\mathbb{E}[x_t]|}.
\]
It measures the spread of the distribution relative to its location; more
precisely, it tells us how many mean values are needed to make up one
standard deviation. For the Ornstein--Uhlenbeck process $x_t$ the dispersion
equals
\begin{equation}
\label{eq:ou_dispersion}
    D(t) = \frac{\sigma}{|b + (x_0 - b)e^{-ct}|}
           \sqrt{\frac{1 - e^{-2ct}}{2c}}.
\end{equation}
The asymptotic dispersion $D=\lim_{t \rightarrow \infty} D(t)$ equals
\[
D=\frac{\sigma}{|b| \sqrt{2c}}
\]
for a stable system ($c > 0$), and
\[
D= \frac{\sigma}{|x_0 - b| \sqrt{-2c}}
\]
for an unstable one ($c < 0$). In both regimes a small absolute reversion rate
produces a large asymptotic dispersion. This follows from the fact
that $|c|$ measures the strength of the force pushing the system towards $b$ in the stable case, $\pm \infty$ in the unstable one. In the
limit $|c| \rightarrow \infty$ the system is driven there `immediately', and
the dispersion vanishes. In the stable case the limit is simply the dispersion
of a distribution with mean $b$ and standard deviation
$\frac{\sigma}{\sqrt{2c}}$. In the unstable case the initial deviation from the
fixed point, $(x_0 - b)$, takes the place of $b$. Consequently, in the
unstable case, the smaller the initial displacement $|x_0 - b|$ from the fixed
point, the greater the asymptotic dispersion.

One caveat should be kept in mind. The coefficient of variation is informative
only when the mean is bounded away from zero. For $b = 0$, the setting used in
our simulations, the stable-case limit is not finite, and the same holds for
the unstable-case limit when $x_0 = b$.  The theorems of the next subsection rely on the displacement and variance.

\subsection{Concealment of instability under standard risk measures}
\label{subsec:theorems}

We now state and prove three results about two elementary risk measures, the
absolute mean displacement and the variance. Figure~\ref{fig:ou_theorems}
illustrates each of them.

The first result compares the absolute mean displacement of a stable and an
unstable process. It shows that the unstable process can move less on average
over a period that can be made arbitrarily long.

\begin{theorem}
\label{thm:smaller_expected_divergence}
    Let $c, \tilde{c} > 0$ and let $x_t$, $\tilde{x}_t$ be two
    Ornstein--Uhlenbeck processes~\eqref{eq:ornstein_uhlenbeck} with the same
    initial value $x_0 = \tilde{x}_0$ and equilibrium point $b = \tilde{b}$,
    but with positive and negative reversion rates $c$ and $-\tilde{c}$,
    respectively. For all $0<\tilde{c}<c$, there exists a time $T>0$ such that
    for $0 \leq t \leq T$ the absolute mean displacement of the unstable system
    $\tilde{x}_t$ is smaller than that of the stable system $x_t$. Moreover,
    \[
    T \geq \frac{\ln\left(\frac{c}{\tilde{c}}\right)}{\tilde{c} + c}
    \]
    and $T \rightarrow \infty$ for $\tilde{c} \rightarrow 0^+$, i.e., this time
    can be arbitrarily long for sufficiently small $\tilde{c}$.
\end{theorem}

\begin{proof}
Define the difference
\begin{equation}
    g(t) := |\mathbb{E}[\tilde{x}_t - \tilde{x}_0]| - |\mathbb{E}[x_t - x_0]|.
\end{equation}
Since $x_0 = \tilde{x}_0$, it follows that
\begin{equation}
    g(t) = |(b-x_0)(1 - e^{\tilde{c}t})| - |(b-x_0)(1 - e^{-ct})|.
\end{equation}
The absolute mean displacement of the unstable system $\tilde{x}_t$ is smaller
(in the weak sense) than that of the stable system $x_t$ if and only if
\begin{equation}
    g(t) \leq 0.
\end{equation}
If $b - x_0 = 0$, the inequality holds for all $t$. For $(b-x_0) \neq 0$ it is
equivalent to
\begin{equation*}
    |1 - e^{\tilde{c}t}| - |1 - e^{-ct}| \leq 0.
\end{equation*}
Thus
\begin{equation*}
    e^{\tilde{c}t} - 1 - 1 + e^{-ct} \leq 0
\end{equation*}
and
\begin{equation*}
    e^{\tilde{c}t} + e^{-ct} - 2 \leq 0.
\end{equation*}
Consider the function $f: \mathbb{R}_+ \rightarrow \mathbb{R}$,
$f(t) := e^{\tilde{c}t} + e^{-ct} - 2$. To locate its extremum we solve
\begin{equation}
    f'(t) = 0.
\end{equation}
It follows that
\begin{align*}
    \tilde{c} e^{\tilde{c}t} - c e^{-ct} &= 0, \\
    \tilde{c} e^{\tilde{c}t} &= c e^{-ct}, \\
     e^{\tilde{c}t + ct} &= \frac{c}{\tilde{c}}, \\
    (\tilde{c} + c)t &= \ln\left(\frac{c}{\tilde{c}}\right), \\
    t &= \frac{\ln\left(\frac{c}{\tilde{c}}\right)}{\tilde{c} + c}.
\end{align*}
Since $f'$ is a continuous function of $t$, $f'(0) = \tilde{c} - c < 0$ and
$\lim_{t \rightarrow \infty} f'(t) = \infty$, the function $f(t)$ attains its
minimum at
\[
t = \frac{\ln\left(\frac{c}{\tilde{c}}\right)}{\tilde{c} + c}.
\]
Given that $f(0) = 0$, the condition $f(t) \leq 0$ is satisfied at least for
\[
t \in \left[0, \frac{\ln\left(\frac{c}{\tilde{c}}\right)}{\tilde{c} + c}\right].
\]
Moreover, as
\[
\frac{\ln\left(\frac{c}{\tilde{c}}\right)}{\tilde{c} + c}
\]
tends to infinity when $\tilde{c}$ approaches 0, $T$ can be made arbitrarily
long for sufficiently small values of $\tilde{c}$.
\end{proof}

Two remarks on this result are in order. First, the absolute mean displacement
\[
|\mathbb{E}[x_t - x_0]| = |(b-x_0)(1 - e^{-ct})|
\]
is, at every $t$, an increasing function of the initial deviation from the
fixed point $|x_0-b|$. In the limiting case $x_0 = b$ the mean displacement of
both processes vanishes identically, so that this measure does not distinguish
between them. For $x_0 \neq b$, however, the factor $|b - x_0|$ cancels in the condition $g(t) \leq 0,$
if the compared systems are identical in the initial value and fixed point parameter.
Neither the bound on $T$ nor the actual time at which the two displacement curves cross depends on the initial deviation, which only scales the size of the displacement.
Second, the bound on $T$ is conservative. It locates the minimum of $f$, not
its return to zero, and the actual crossing of the two displacement curves may
come considerably later (see Figure~\ref{fig:ou_theorems}(b)).

Variance behaves differently. When the stable and unstable processes share the
same volatility parameter $\sigma$, the variance of the unstable one is the
larger at every instant, so that -- unlike displacement -- variance registers
the instability immediately in this symmetric setting.

\begin{theorem}
\label{thm:variance_equal_sigma}
    Let $c, \tilde{c} > 0$ and let $x_t$, $\tilde{x}_t$ be two
    Ornstein--Uhlenbeck processes~\eqref{eq:ornstein_uhlenbeck} with the same
    volatility parameter $\sigma = \tilde{\sigma}$, but with positive and
    negative reversion rates $c$ and $-\tilde{c}$, respectively. Then the
    variance of the stable process $\operatorname{Var}(x_t)$ never exceeds the variance
    of the unstable process $\operatorname{Var}(\tilde{x}_t)$ at the same point in
    time~$t$.
\end{theorem}

\begin{proof}
Define the difference
\begin{equation}
    g(t) := \operatorname{Var}(x_t) - \operatorname{Var}(\tilde{x}_t).
\end{equation}
The variance of the stable system $\operatorname{Var}(x_t)$ is smaller (in the weak
sense) than the variance of the unstable system $\operatorname{Var}(\tilde{x}_t)$ if
and only if
\begin{equation}
    g(t) \leq 0.
\end{equation}
This reads
\begin{equation*}
      \frac{\sigma^2}{2c}(1 - e^{-2ct})
      \leq \frac{\sigma^2}{2\tilde{c}}(e^{2\tilde{c}t} - 1),
\end{equation*}
which is equivalent to
\begin{equation*}
    \tilde{c} + c \leq ce^{2\tilde{c}t} + \tilde{c}e^{-2ct}.
\end{equation*}
Let the function $f: \mathbb{R}_+ \rightarrow \mathbb{R}$ be defined as
\[
f(t) := ce^{2\tilde{c}t} + \tilde{c}e^{-2ct} - (\tilde{c} + c).
\]
Then
\begin{equation*}
    f'(t) = 2c\tilde{c}(e^{2\tilde{c}t} - e^{-2ct}) \geq 0.
\end{equation*}
Hence $f(t)$ is an increasing function of $t$ with initial value $f(0) = 0$,
and $f(t) \geq 0$ for all $t \geq 0$. As a consequence,
$g(t) = \operatorname{Var}(x_t) - \operatorname{Var}(\tilde{x}_t) \leq 0$ for all $t \geq 0$,
which completes the proof.
\end{proof}

Theorem~\ref{thm:variance_equal_sigma} can also be read off directly from \eqref{eq:ou_var_integral}. For every $t > 0$ the integrand $e^{-2cu}$ is strictly decreasing in $c$, so with a common volatility $\sigma$ the variance is a strictly decreasing function of the reversion rate. Hence, for equal volatilities, a process with a smaller reversion rate always has the larger variance, whatever the signs of the rates; Theorem~\ref{thm:variance_equal_sigma} is the special case of a stable and an unstable process.

Theorem~\ref{thm:variance_equal_sigma} has an important consequence for the interpretation of all the results of this paper. It is not true that every risk measure fails to detect instability, nor even that the two measures considered here fail to do so under all circumstances. When the volatility parameters are equal, variance does not rank the unstable process as the less risky one, at any instant of the observation period, including its very beginning. 

The situation changes when the volatilities differ. Once the unstable process
has a lower volatility, the third result shows that any reduction is enough
for the unstable process to display the smaller variance for some time --
again, for a period that can be made arbitrarily long. Unlike in Theorems~\ref{thm:smaller_expected_divergence} and~\ref{thm:variance_equal_sigma}, where the reversion rate of the unstable process is written as $-\tilde{c}$ with $\tilde{c} > 0$, in Theorem~\ref{thm:smaller_variance} $\hat{c}$ denotes the reversion rate itself, since the first part of the theorem holds for rates of arbitrary sign.

\begin{theorem}
\label{thm:smaller_variance}
    Let $\hat{x}_t$ and $x_t$ be two Ornstein--Uhlenbeck
    processes~\eqref{eq:ornstein_uhlenbeck} with respective reversion rates
    $\hat{c}, c \in \mathbb{R}$, and such that the volatility parameter of the
    first process is smaller than that of the second one:
    $\hat{\sigma} < \sigma$. Then there exists $T > 0$ such that
    $\operatorname{Var}(\hat{x}_t) \leq \operatorname{Var}(x_t)$ for $t \in [0, T]$. Moreover,
    if $\hat{x}_t$ is an unstable process with $\hat c < 0$ and $x_t$ is a
    stable process with $c > 0$, then
    \[
    T \geq \frac{\ln(\sigma) - \ln(\hat{\sigma})}{(c-\hat{c})}
    \]
    and $T \rightarrow \infty$ as $\hat{\sigma} \rightarrow 0$.
\end{theorem}

\begin{proof}
Consider the function
\begin{equation}
\begin{aligned}
  f(t) &:= \operatorname{Var}(\hat{x}_t) - \operatorname{Var}(x_t) \\
       &= \frac{\hat{\sigma}^2}{2\hat{c}}(1 - e^{-2\hat{c}t})
        - \frac{\sigma^2}{2c}(1 - e^{-2ct}).
\end{aligned}
\end{equation}
Its derivative with respect to $t$ equals
\begin{equation}
    f'(t) = \hat{\sigma}^2 e^{-2\hat{c}t} - \sigma^2 e^{-2ct}.
\end{equation}
The derivative $f'$ is a continuous function of $t$,
$f'(0) = \hat{\sigma}^2 - \sigma^2 < 0$ by assumption, and $f(0) = 0$. Therefore
there exists $T>0$ such that $\operatorname{Var}(\hat{x}_t) - \operatorname{Var}(x_t) \leq 0$
for $t \leq T$.

Moreover, the second derivative of $f$ equals
\begin{equation}
    f''(t) = -2\hat{c} \hat{\sigma}^2 e^{-2\hat{c}t}
             + 2c \sigma^2 e^{-2ct}.
\end{equation}
If $x_t$ is a stable system ($c > 0$) and $\hat{x}_t$ is unstable
($\hat{c} < 0$), then $f'' > 0$. In that case the derivative $f'$ is an
increasing function of $t$. In order to solve $f'(t)=0,$
we write
\begin{align*}
    \hat{\sigma}^2 e^{-2\hat{c}t} - \sigma^2 e^{-2ct} &= 0, \\
     e^{-2\hat{c}t + 2ct} &= \frac{\sigma^2}{\hat{\sigma}^2}, \\
    2(c - \hat{c})t &= \ln\left(\frac{\sigma^2}{\hat{\sigma}^2}\right), \\
    t &= \frac{\ln(\sigma) - \ln(\hat{\sigma})}{(c-\hat{c})}.
\end{align*}
Thus
\[
0 = f'\left(\frac{\ln(\sigma) - \ln(\hat{\sigma})}{(c-\hat{c})}\right).
\]
Therefore $f'(t) \leq 0$ for
\[
t \in \left[0, \frac{\ln(\sigma) - \ln(\hat{\sigma})}{(c-\hat{c})}\right],
\]
and consequently $\operatorname{Var}(\hat{x}_t) \leq \operatorname{Var}(x_t)$ for
\[
t \leq \frac{\ln(\sigma) - \ln(\hat{\sigma})}{(c-\hat{c})}.
\]
As
\[
\frac{\ln(\sigma) - \ln(\hat{\sigma})}{(c-\hat{c})} \rightarrow \infty
\]
when $\hat{\sigma} \rightarrow 0$, the time $T$ can be arbitrarily long for
sufficiently small $\hat{\sigma}$.
\end{proof}

Theorem~\ref{thm:smaller_variance} mirrors
Theorem~\ref{thm:smaller_expected_divergence}. The smaller the volatility
$\hat\sigma$ of the unstable system, the longer its variance stays below that
of the stable one. As before, the bound on $T$ is a
guarantee rather than an estimate.

It is also worth highlighting that even when an unstable process appears less risky under one of the two measures, this holds only over a finite, although possibly arbitrarily long, period: since the variance of the unstable process grows without bound, while that of the stable process remains bounded by $\frac{\sigma^2}{2c}$, and the same holds for the absolute mean displacement whenever $x_0 \neq b$, both measures eventually rank the unstable process as the riskier one. The concealment of instability described in Theorems~\ref{thm:smaller_expected_divergence} and~\ref{thm:smaller_variance} is therefore not indefinite: it depends on the choice of the measure, on the relation between the parameters of the two processes, and on the length of the observation window.

\subsection{Simulation results and interpretation}
\label{subsec:simulations}

All simulations use the fixed point $b = 0$ and the initial value $x_0 = 0.25$, and were carried out in Python with the NumPy, SciPy and Matplotlib libraries. Two discretisation schemes were used, on the time grid $t_k = k\,\Delta t$, $k = 0, 1, 2, \dots$, with $\xi_0, \xi_1, \dots$ denoting independent standard normal random variables.

\begin{figure*}[!t]
  \centering
  \includegraphics[width=\linewidth]{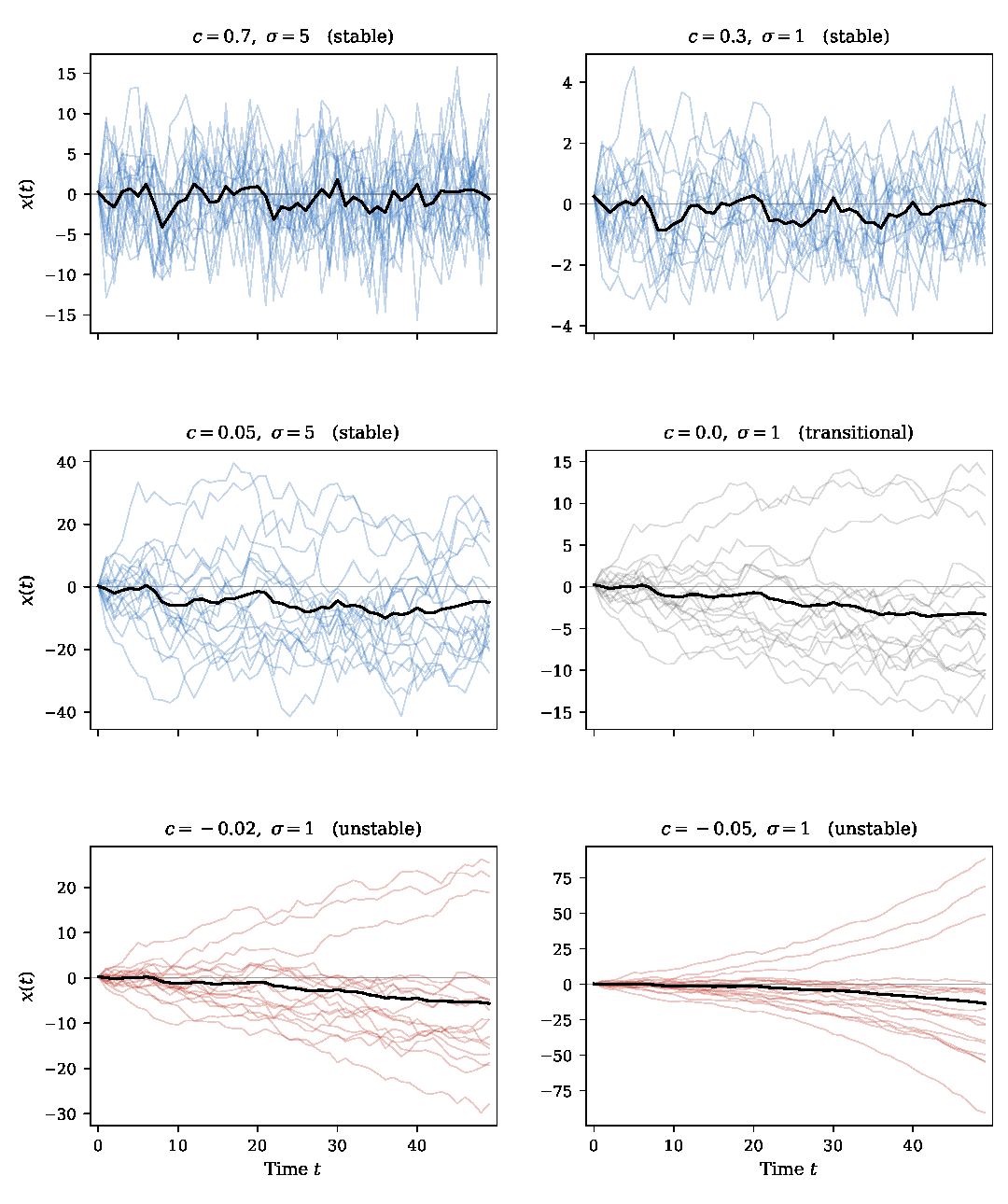}
  \caption{Sample trajectories of the extended Ornstein--Uhlenbeck process
  \eqref{eq:ornstein_uhlenbeck} for different values of the reversion rate $c$
  and the volatility $\sigma$. The horizontal axis shows time steps and the
  vertical axes the values of the trajectories; note that the vertical scales
  differ between panels. Colours encode the regime (blue: stable, $c>0$; grey:
  critical, $c=0$; red: unstable, $c<0$), and the solid black line in each
  panel is the empirical ensemble mean. The simulations use the Euler--Maruyama
  discretisation \eqref{eq:euler} of \eqref{eq:ornstein_uhlenbeck} with time step $\Delta t=1$, fixed point $b = 0$
  and initial value $x_0 = 0.25$.}
  \label{fig:ou_trajectories}
\end{figure*}

The trajectories in Figure~\ref{fig:ou_trajectories} were generated with the Euler--Maruyama scheme
\begin{equation}
\label{eq:euler}
    x_{k+1} = x_k + c\,(b - x_k)\,\Delta t + \sigma \sqrt{\Delta t}\; \xi_k
\end{equation}
with time step $\Delta t = 1$ and $50$ grid points ($t = 0, 1, \dots, 49$). For each of the six parameter pairs $(c, \sigma)$, $18$ trajectories were generated. The same set of standard normal variates (NumPy generator with seed $0$) was used for all parameter pairs, so that the panels differ only through the values of $c$ and $\sigma$. The black line in each panel is the arithmetic mean of the $18$ trajectories at each time step. 
With $\Delta t = 1$ the scheme \eqref{eq:euler} is only a coarse approximation of \eqref{eq:ornstein_uhlenbeck}: its one-step autoregressive coefficient equals $1 - c\,\Delta t$ instead of $e^{-c\,\Delta t}$. 
Nevertheless, this example illustrates that even the straightforward translation of the model into the discrete time preserves the fundamental behaviour of the paths, namely the transition from the centrally reverting to exponentially diverging trend along with the changing sign of the reversion coefficient.
Figure~\ref{fig:ou_trajectories} is therefore intended only as a qualitative illustration of the three regimes.

\begin{figure*}[!t]
  \centering
  \includegraphics[width=\linewidth]{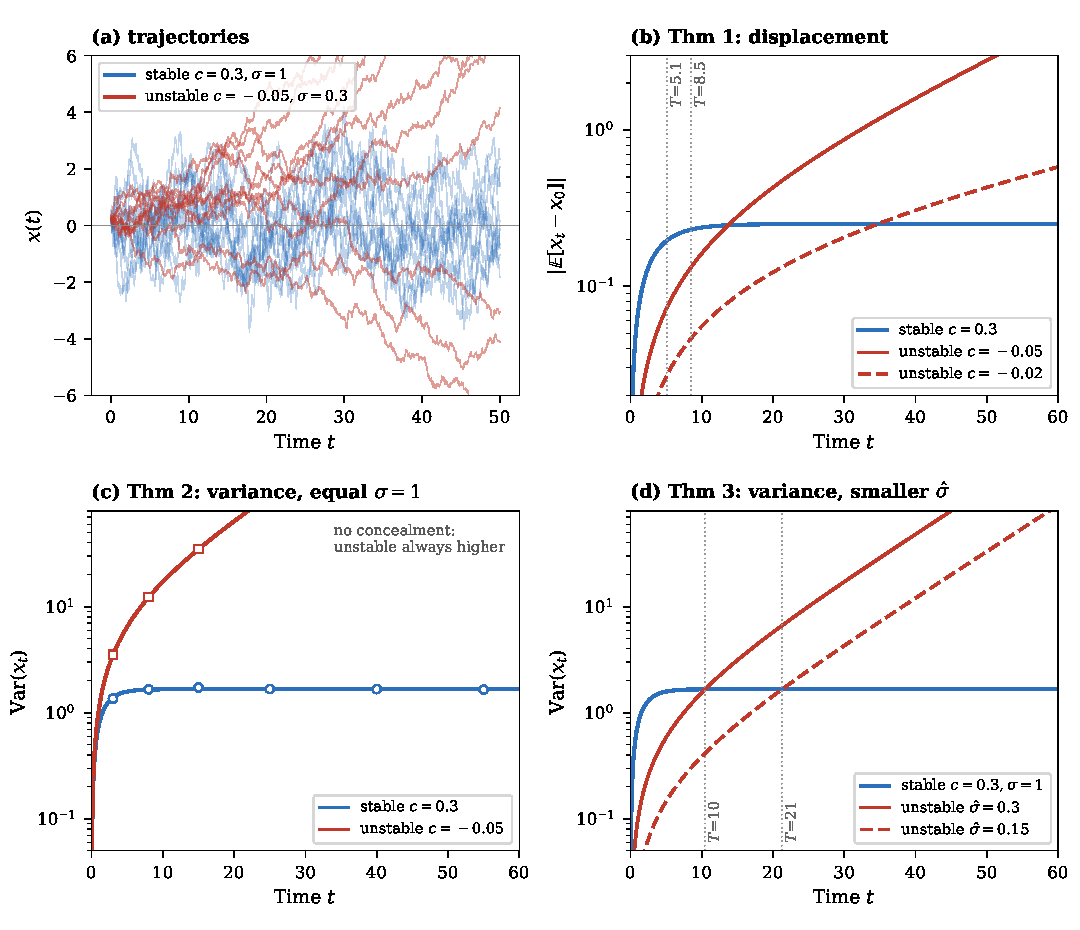}
  \caption{Illustration of Theorems~\ref{thm:smaller_expected_divergence}--\ref{thm:smaller_variance}.
  (a)~Sample trajectories of a stable process ($c = 0.3$, $\sigma = 1$, blue)
  and an unstable one ($c = -0.05$, $\sigma = 0.3$, red).
  (b)~Absolute mean displacement $|\mathbb{E}[x_t - x_0]|$ of the stable
  process ($c = 0.3$) and of unstable processes with $c = -0.05$ and
  $c = -0.02$; the dotted vertical lines mark the lower bounds on $T$ given by
  Theorem~\ref{thm:smaller_expected_divergence}.
  (c)~Variance of a stable ($c = 0.3$) and an unstable ($c = -0.05$) process
  with equal volatility $\sigma = 1$; the unstable variance is the larger one
  at all times. 
  (d)~Variance of the stable process ($c = 0.3$, $\sigma = 1$) and of unstable
  processes ($c = -0.05$) with smaller volatilities $\hat\sigma = 0.3$ and
  $\hat\sigma = 0.15$; the dotted vertical lines mark the times at which the
  variances cross.
  Panels (b)--(d) use logarithmic vertical axes. As in
  Figure~\ref{fig:ou_trajectories}, $b = 0$ and $x_0 = 0.25$; the sample paths
  are simulated with the exact scheme \eqref{eq:exact_scheme} with time step $\Delta t = 0.05$.}
  \label{fig:ou_theorems}
\end{figure*}

\begin{figure*}[!t]
  \centering
  \includegraphics[width=\linewidth]{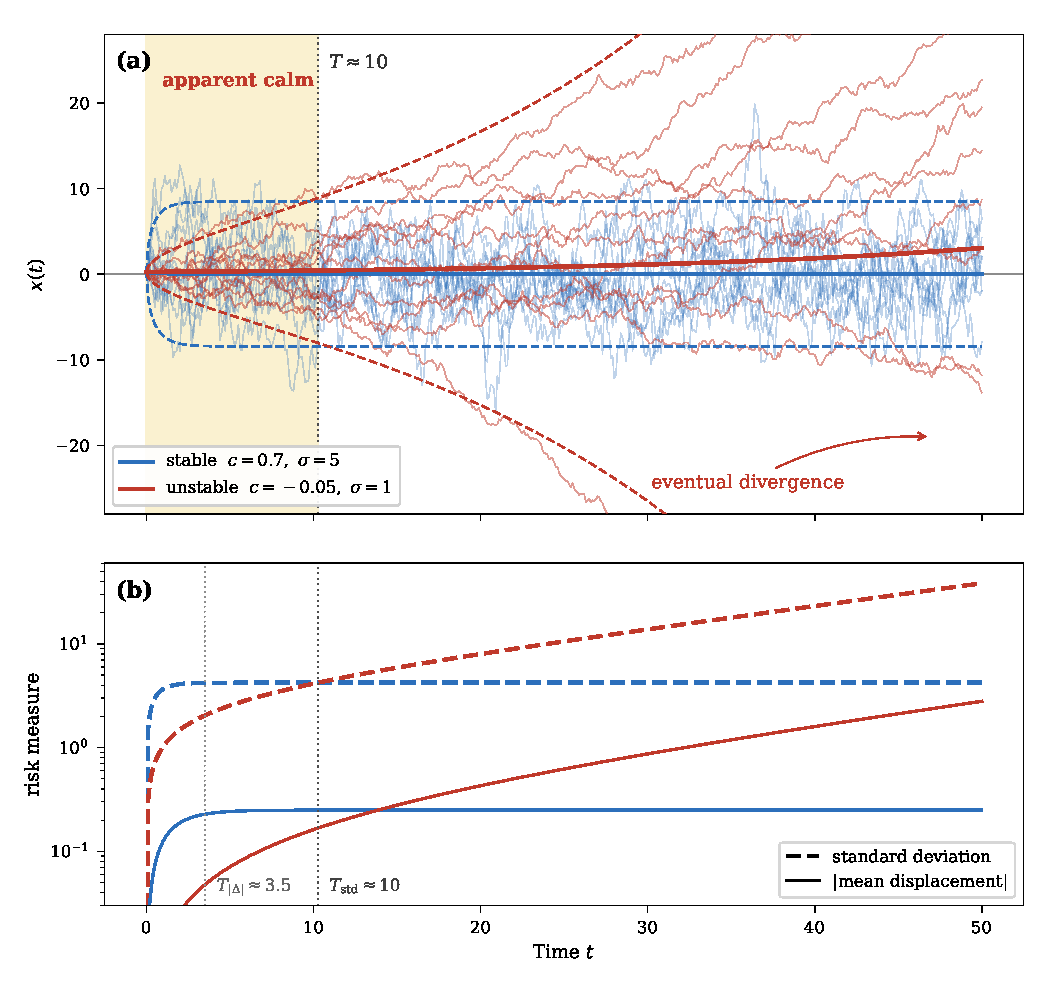}
  \caption{Concealment of instability for a stable process
  ($(c, \sigma) = (0.7, 5)$, blue) and an unstable one
  ($(c, \sigma) = (-0.05, 1)$, red).
  (a)~Sample trajectories together with the analytical mean (thick solid
  lines) and the mean $\pm$ two standard deviations (thick dashed lines); the
  shaded area marks the initial window of apparent calm, which ends at
  $T \approx 10$.
  (b)~Standard deviation (dashed) and absolute mean displacement (solid) of
  both processes on a logarithmic scale; the dotted vertical lines mark
  $T_{|\Delta|} \approx 3.5$, the lower bound given by
  Theorem~\ref{thm:smaller_expected_divergence}, and
  $T_{\mathrm{std}} \approx 10$, the time at which the standard deviations
  cross. As in Figure~\ref{fig:ou_trajectories}, $b = 0$ and $x_0 = 0.25$; the
  sample paths are simulated with the exact scheme \eqref{eq:exact_scheme} with time step
  $\Delta t = 0.1$.}
  \label{fig:ou_concealment}
\end{figure*}

The trajectories in Figures~\ref{fig:ou_theorems} and~\ref{fig:ou_concealment} were generated with an exact scheme. Applying the solution \eqref{eq:ou_solution} over a single time step $[t_k, t_{k+1}]$ gives
\begin{equation}
\label{eq:exact_scheme}
    x_{k+1} = b + (x_k - b)\, e^{-c\,\Delta t} + \sqrt{\frac{\sigma^2}{2c}\left(1 - e^{-2c\,\Delta t}\right)}\; \xi_k ,
\end{equation}
that is, given $x_k$, the value $x_{k+1}$ is normally distributed with mean $b + (x_k - b)e^{-c\Delta t}$ and variance $\frac{\sigma^2}{2c}(1 - e^{-2c\Delta t})$, which is positive for either sign of $c$. 
In Figure~\ref{fig:ou_theorems}(a), $10$ trajectories of each process were simulated on $[0, 50]$ with $\Delta t = 0.05$. In Figure~\ref{fig:ou_concealment}(a), $9$ trajectories of the stable and $11$ trajectories of the unstable process were simulated on $[0, 50]$ with $\Delta t = 0.1$. Random numbers were drawn from NumPy's default generator (PCG64) with fixed seeds.

Figure~\ref{fig:ou_trajectories} shows trajectories of the extended process
\eqref{eq:ornstein_uhlenbeck} across a range of parameters. For slightly
negative reversion rates the absolute mean displacement is initially smaller
than for clearly positive ones, as Theorem~\ref{thm:smaller_expected_divergence}
predicts. A barely negative $c$ exerts only a weak push on the trend, so the
paths stay relatively close to the initial value $x_0$, much like pure random
noise ($c = 0$). A larger positive $c$, by contrast, drags trajectories quickly
towards the equilibrium point and produces a considerably larger mean
displacement. In line with Theorem~\ref{thm:smaller_variance}, trajectories
with positive $c$ and a larger $\sigma$ also show greater variance early on;
the contrast between $(c, \sigma) = (-0.02, 1)$ and $(c, \sigma) = (0.7, 5)$ is
especially clear. As $c$ becomes more negative, the exponential trend
increasingly dominates the noise, whereas strongly mean-reverting paths
oscillate sharply around the equilibrium point~$0$. 
For a while, then,
negative-reversion trajectories can look less abrupt and less risky than
positive-reversion ones under the criteria of mean displacement and variance, provided the absolute values of the unstable
process's parameters are small relative to those of the stable process.

Figure~\ref{fig:ou_theorems} pairs representative trajectories with the three
results of Section~\ref{subsec:theorems}. Panel~(a) shows sample paths of a
stable process ($c = 0.3$, $\sigma = 1$) and an unstable one ($c = -0.05$,
$\sigma = 0.3$). The unstable paths remain near $x_0$ for a long time, again
resembling pure noise, while the stable paths are pulled quickly towards the
equilibrium point and oscillate around it. The remaining panels isolate the
two risk measures. Panel~(b) illustrates
Theorem~\ref{thm:smaller_expected_divergence}. Because the mean
\eqref{eq:ou_mean} does not involve $\sigma$, the comparison holds whatever the
volatilities are: the absolute mean displacement of the unstable process lies
below that of the stable one up to a time that lengthens as the negative
reversion rate approaches~$0$. The dotted lines mark the bounds guaranteed by
the theorem, $T \approx 5.1$ for $c = -0.05$ and $T \approx 8.5$ for
$c = -0.02$; the curves themselves cross much later, which shows how
conservative the bound is. The length of this window is governed by the reversion rates alone: the closer $-\tilde{c}$ is to zero, the longer the unstable process appears steadier when judged by displacement from the starting point. 
If the compared systems are identical in the initial value and the long-term mean parameter,
the initial deviation $|x_0 - b|$ does not affect the length of the window, but it scales the displacement itself, so that the more closely the system is initially centred on $b$, the smaller the displacement it shows. In the limiting case $x_0 = b$ this
measure does not distinguish the two processes at all. An assessment based on
this criterion would thus allow the unstable process to conceal the possibility
of abrupt behaviour associated with negative $c$ more effectively than the
standard process with positive $c$. Panel~(c) illustrates
Theorem~\ref{thm:variance_equal_sigma}: with a common $\sigma$ the unstable
process has the larger variance at every instant, and the instability is not
concealed under this criterion. In this setting, variance performs as one would expect of a risk measure: it ranks the process whose deviations from equilibrium are amplified as the riskier one from the start of the observation period. 
Panel~(d) illustrates Theorem~\ref{thm:smaller_variance}. Giving the unstable
process a smaller volatility $\hat\sigma$ is enough to push its variance below
that of the stable process -- until $T \approx 10.5$ for $\hat\sigma = 0.3$ and
$T \approx 21$ for $\hat\sigma = 0.15$ -- and the window keeps widening as
$\hat\sigma$ decreases. The smaller the volatility of the unstable process, the
longer it can be regarded as the more favourable of the two under a variance
criterion, although its instability $c < 0$ is unchanged. Taken together, the panels show that both measures can
be made to rank the unstable process as the less risky one over an initial period
of arbitrary length, although for variance this requires the volatilities to
differ. In all cases shown in the figure, however, this period is finite, and its length depends on the relation between the parameters of the two processes; once it ends, both measures rank the unstable process as the riskier one.

Figure~\ref{fig:ou_concealment} follows a single representative pair through
time: a stable process with $(c, \sigma) = (0.7, 5)$ and an unstable one with
$(c, \sigma) = (-0.05, 1)$. Panel~(a) overlays sample trajectories of both
processes with their analytical means and $\pm$~two standard deviation envelopes. The unstable
process must diverge eventually. Yet its small reversion rate and volatility
keep its paths close to $x_0$ for a long initial interval, during which its
spread stays well inside that of the stable process; this is the shaded window
of ``apparent calm''. The stable process, meanwhile, settles quickly around its
equilibrium and oscillates there with an amplitude set by its larger
volatility. Only later does the exponential trend take over, and the unstable
trajectories then disperse without bound. Panel~(b) plots the two risk
measures, the standard deviation and the absolute mean displacement, on a
logarithmic scale. Both are smaller for the unstable process over an initial
period. The standard deviations cross at $T_{\mathrm{std}} \approx 10$, in
agreement with Theorem~\ref{thm:smaller_variance} and well beyond the bound it
guarantees. For displacement, the dotted line at $T_{|\Delta|} \approx 3.5$
marks the lower bound of Theorem~\ref{thm:smaller_expected_divergence}, while
the curves themselves cross only at around $t \approx 14$. In this example,
therefore, displacement conceals the instability for longer than variance
does. Both windows can be widened at will by reducing the absolute values of
the unstable process's parameters relative to those of the stable one.

In summary, an unstable system with a negative reversion rate $c < 0$ can
show less trajectory variability than a stable system with suitably different
parameters, for some period of time. 
The closer the reversion rate $c$ of the unstable system is to $0$, and, for variance, the smaller its volatility relative to that of the stable system, the longer the unstable system can be regarded as relatively low-risk under the criteria of displacement and variance. A small initial deviation $|b - x_0|$ further reduces the displacement of the unstable system, but does not lengthen the period during which it appears less risky
when the compared systems are identical in the initial and fixed point parameters. On the other hand, as $\mathbb{E}[x_t - x_0]= (b-x_0)(1 - e^{-ct}), $ the decrease in the initial deviation only for the unstable system increases the time for which its absolute mean displacement remains lower. Those phenomena reflects the fact that a weak instability takes time to become visible. As a consequence,
given suitable parameter values for both systems, a process that diverges
in the long run ($c < 0$) can appear more favourable than a stable one
($c > 0$) over an arbitrarily long finite period. The weaker the instability, the
longer this effect persists. In financial terms, a market described by such a
process could exhibit small fluctuations over an extended period while its
dynamics are unstable. This conclusion is, however, restricted to the indicators and parameter configurations specified in Theorems~\ref{thm:smaller_expected_divergence} and~\ref{thm:smaller_variance}. As Theorem~\ref{thm:variance_equal_sigma} shows, variance identifies the unstable process as the riskier one whenever the volatilities are equal, and the period during which either indicator ranks the unstable process as the less risky one is always finite (for the displacement, provided that $x_0 \neq b$). The results therefore do not imply that risk measures in general, or the two measures considered here in all circumstances, fail to detect instability.
The factors that suppress
initial variability -- a small distance $|b - x_0|$ to the fixed point, which reduces the displacement, and a reversion rate $c$ close to $0$, which reduces both the displacement and the variance -- are, moreover, the same factors that raise long-run uncertainty as
measured by asymptotic dispersion. In particular, a small initial displacement
$|x_0 - b|$ from the fixed point, which, taken at face value, appears to be the
more favourable starting position, leads in the unstable case to a greater
relative variability of the system in the long run. This is consistent with a
view common in systemic-risk research, according to which long periods of
apparently secure dynamics may be followed by increased risk.

\section{Conclusions and discussion}
\label{sec:conclusion}

We have studied the Ornstein–Uhlenbeck equation without the usual restriction to positive mean-reversion rates. The equation itself is unchanged, but admitting 
$c < 0$
changes the qualitative behaviour of its solutions: the equilibrium becomes repelling. A single equation is able to describe a self-correcting or a diverging regime, with scaled Brownian motion ($c = 0$) as the boundary case between them. The resulting process can be read both as a continuous-time, stochastic counterpart of the credit-market UMWE model \citep{fortuna_unified_2025}, and as the classical Ornstein–Uhlenbeck equation considered over the full range of its reversion parameter.

The central result concerns the extent to which instability can remain
undetected by selected indicators. An unstable
system can appear less volatile than a stable one, as judged by mean
displacement and variance, for an arbitrarily long finite time. The closer the reversion rate of the unstable system is to zero and, for variance, the lower its volatility relative to that of the stable system, the longer this period of apparent stability lasts. A reversion rate close to zero and a small initial deviation from equilibrium also increase the long-run relative dispersion of the unstable system.
Prolonged periods of seemingly secure
behaviour are therefore not, in themselves, evidence of stability; they may
coexist with an instability which, in the UMWE model \citep{fortuna_unified_2025}, arises as a systemic, endogenous trend from the mutual interactions between banks and companies financing their business with debt.  At the same time, the results do not show that risk measures fail in general. Theorem~\ref{thm:variance_equal_sigma} shows that variance identifies the unstable process as the riskier one whenever the volatilities are equal, and under both indicators the concealment is limited to a finite observation window whose length depends on the parameters of the processes. Whether instability is concealed thus depends on the indicator, on the parameter configuration and on the observation horizon.

These findings bear directly on the practice of risk estimation. Methods based
on mean--variance analysis are common in financial modelling and often form the
basis of trading strategies, the design of pension schemes and the setting of
bank reserves \citep{taleb_black_2007, markowitz_portfolio_1952,
tuckman_fixed_2022}. 
Our results show that, for suitable parameter configurations, such measures may fail to reveal instability over a finite observation window.

The present analysis has several limitations, which also point to directions for further work. All three theorems compare moments of the marginal distribution at a
fixed time, computed with known parameters. In practice the parameters must be
estimated, often from a single realised path, and telling a reversion rate
slightly below zero from one at or slightly above zero on a finite sample is a
difficult statistical problem in its own right, closely related to inference in non-ergodic diffusion models \citep{basawa_asymptotic_1983} and to tests for mildly explosive behaviour in discrete time \citep{phillips_limit_2007, phillips_explosive_2011, phillips_testing_2015}. Finally, the parameters are held
constant, whereas in reality the degree of stability
itself can often evolve.

This last point marks the natural next step. In the stochastic setting we have
so far considered only a fixed value of $c$, which isolates the effect of its
sign; a possibly time-varying $c$ is already part of the deterministic framework of
\citet{fortuna_unified_2025}. More generally, a reversion process $c_t$ able to
move between positive and negative values could be introduced into the general
framework of one-factor short-rate models, of which the Hull--White
\citep{hull_pricing_1990} and Black--Karasinski \citep{black_bond_1991} models
are prominent examples. The same idea extends to multi-factor frameworks such
as the models of \citet{longstaff_interest_1992} and \citet{chen_interest_1996}.
It also fits naturally into regime-switching models. In the simplest version,
$c$ would take one of two values of opposite sign, representing stable and
unstable phases of the economy, with transitions between them occurring with
specified probabilities.

The concealment of instability studied here, where the instability itself originates in the amplification mechanism between banks and companies interacting in the credit market \citep{fortuna_unified_2025}, illustrates the complexity of systemic-risk research.
 In that field,
overlooking or underestimating a single source of risk or channel of contagion
can have severe consequences for financial institutions, governments and
individuals. Prominent examples include the subprime mortgage crisis, the
systemic risk transmitted to European gas and oil markets by the
Russia--Ukraine conflict \citep{zhou_dynamics_2023}, and the situation in the
Middle East \citep{elroi_risk_2024}. Other studies have exposed further,
possibly neglected, weak points: risk originating in smaller banks
\citep{raykov_asymmetric_2026}, in wealth management products
\citep{aftab_funding_2026} and in climate-related hazards
\citep{fatica_floods_2026}, as well as the contagion links between base
interest rates, the interbank lending market and the valuation of financial
instruments \citep{fortuna_role_2025}. More research of this kind is needed if
risks are to be detected early enough for their consequences to be prevented.
This assessment is also supported by empirical evidence:
\citet{li_systemic_2026} show empirically that newly constructed methods can improve forecasting ability.

\printcredits

\section*{Declaration of competing interest}
The authors declare that they have no known competing financial interests or personal relationships that could have appeared to influence the work reported in this paper.

\section*{Funding}
This research did not receive any specific grant from funding agencies in the public, commercial, or not-for-profit sectors.

\section*{Data availability}
No data were used for the research described in the article. The Python code used to generate the simulations and figures is available from the corresponding author upon reasonable request. 

\section*{Declaration of generative AI and AI-assisted technologies in the manuscript preparation process}
During the preparation of this work the authors used Generative Artificial Intelligence in order to optimize the language and style of this paper. After using this tool, the authors reviewed and edited the content as needed and take full responsibility for the content of the published article.

\bibliographystyle{cas-model2-names}

\bibliography{bibliography}


\bio{}
Kamil Fortuna obtained his M.S. in Mathematics from the Wrocław University of Science and Technology, Poland. He is currently a PhD student at Wrocław University of Science and Technology and a quantitative analyst at Allianz Quantitative Analytics. 
He is primarily interested in alternative approaches to quantitative finance, including network science and complex systems analysis. 
\endbio

\bio{}
Janusz Szwabiński obtained his B.Sc. in Physics from the University of Wrocław, Poland, and
his Ph.D. in Science from Saarland University in Saarbrücken, Germany. He held postdoctoral
positions at the University of Wrocław, Poland, and the University of Geneva, Switzerland. He
is currently a university professor in the Department of Applied Mathematics at the Wrocław
University of Science and Technology and the chair of the Polish chapter of EU-MATH-IN, a
European Service Network of Mathematics for Industry and Innovation. He is mainly interested in
complex systems and has a track record in multidisciplinary research, with applications in statistical physics, biology, social science and economy.\endbio

\end{document}